\documentclass[reprint,aps,physrev,superscriptaddress,amsmath,amssymb,floatfix]{revtex4-2}
\usepackage{amsthm}
\usepackage{graphicx}%
\usepackage{dcolumn}%
\usepackage{bm}%
\usepackage{extarrows}%
\usepackage[roman]{complexity}
\usepackage{braket}
\usepackage{quantikz}
\usepackage{subcaption}
\usepackage{caption}

\begin{document}

\title{Gradient-free sequential optimization in a variational quantum algorithm for solving the Poisson equation}

\author{Pei Luo}
\email{luo-p@g.ecc.u-tokyo.ac.jp}
\affiliation{Department of Nuclear Engineering and Management, Graduate School of Engineering, The University of Tokyo}
\author{Haifeng Lang}
\affiliation{Department of Nuclear Engineering and Management, Graduate School of Engineering, The University of Tokyo}
\author{Kenji Hirohata}
\affiliation{Corporate Research and Development Center, Toshiba Corporation}
\author{Takeshi Sato}
\affiliation{Department of Nuclear Engineering and Management, Graduate School of Engineering, The University of Tokyo}
\affiliation{Photon Science Center, School of Engineering, The University of Tokyo}
\affiliation{Research Institute for Photon Science and Laser Technology, The University of Tokyo}

\begin{abstract}
Variational quantum algorithms (VQAs) have been proposed as a promising approach for solving partial differential equations on quantum computers, including the Poisson equation based on a variational energy formulation. In practice, however, their performance depends strongly on the classical optimization procedure, especially under finite-shot sampling. In this work, we study gradient-free optimization for a VQA solving the Poisson equation, focusing on a sequential optimization method that takes advantage of the trigonometric structure of the cost function with respect to individual circuit parameters. For the Poisson cost considered here, the one-parameter cost profile is a ratio of sinusoidal linear forms and can therefore be reconstructed from five cost-function evaluations. We compare this optimizer with BFGS, supplied with analytic gradients, and COBYLA in simulations of a hardware-efficient ansatz (HEA) under ideal and finite-shot sampling conditions. With only 1000 shots per measurement, all runs of the sequential optimizer reach a fidelity above 0.99, whereas none of the BFGS or COBYLA runs do, and the sequential optimizer requires fewer cost-function evaluations than BFGS. It also scales better than BFGS: with 1000 shots, it maintains median fidelities of at least 0.98 for up to 6 qubits with 2--8 layers, whereas BFGS fails in all runs for the 4--6-qubit circuits tested, even with a rescaled cost. We show that BFGS fails under sampling because the decrease of the cost in its line search is smaller than the shot noise, even though the gradient itself is estimated accurately.
\end{abstract}


\maketitle

\section{Introduction}

The Poisson equation is one of the most fundamental partial differential equations (PDEs) in science and engineering, which describes how a scalar quantity, such as an electric potential, a gravitational potential, temperature, or pressure, varies in space under the influence of a source term\cite{griffiths2023introduction,renardy2004introduction,evans2022partial,chung2010computational}. However, as the dimensionality or resolution of the problem increases, the computational cost of solving the resulting large, sparse linear systems (often obtained from finite difference or finite element discretizations) becomes a significant bottleneck.\cite{zienkiewicz2005finite,saad2003iterative,leveque2007finite} This challenge is further compounded when simulating physical systems in three or more dimensions or when handling complex boundary conditions\cite{trefethen1997numerical,quarteroni2006numerical}.

Quantum computing offers an alternative computational paradigm that may address these challenges
\cite{nielsen2010quantum,harrow2009quantum,childs2017quantum,berry2015simulating,clader2013preconditioned}.
By encoding the problem into quantum states and leveraging quantum parallelism, quantum algorithms can in principle solve certain linear systems with exponential or polynomial speedups compared with classical methods
\cite{harrow2009quantum,childs2017quantum}.
Variational quantum algorithms (VQAs) provide a complementary hybrid quantum-classical approach based on parameterized quantum circuits and classical optimization loops
\cite{mcclean2016theory,kandala2017hardware,peruzzo2013variational,cerezo2021variational,fedorov2022vqe,lubasch2020variational,kyriienko2021solving}.

Despite their promise, VQAs suffer from several limitations associated with the optimization of parameterized quantum circuits. Most notably, gradient-based optimizers such as the Broyden--Fletcher--Goldfarb--Shanno (BFGS) method can face the barren plateau problem, where gradients become exponentially small with increasing qubit number or circuit depth, leading to stagnation in optimization \cite{mcclean2018barren,cerezo2021cost,holmes2022connecting,wang2021noise}. For the Poisson cost function considered here, Ref.~\cite{sato2021variational} showed that the gradient magnitude decreases with the number of qubits because the cost contains global terms.
These issues can be exacerbated in expressive ansatzes such as the hardware-efficient ansatz
\cite{kandala2017hardware,ortiz2021entanglement}.
Furthermore, quantum measurements introduce statistical errors when expectation values are estimated using a finite number of measurement shots, further impeding optimization
\cite{arrasmith2020operator}.
These challenges motivate the exploration of gradient-free optimization methods that can reduce sensitivity to small gradients and finite-shot statistical fluctuations
\cite{nakanishi2020sequential,stokes2020quantum}.

In this study, the Poisson equation is chosen as a benchmark problem to investigate and compare such optimization strategies under ideal and finite-shot quantum-simulation conditions. The variational energy formulation used here was proposed in Ref.~\cite{sato2021variational}. Subsequent work has extended variational Poisson solvers to alternative encodings and to multidimensional or mixed-boundary-condition settings\cite{hunout2025lagrange,choi2025multidimensional,chung2026vqapoisson}. The effect of finite-shot statistical errors on sequential optimization has also been analyzed in the VQE context\cite{endo2023optimal}. Here we specifically apply sequential optimization to the energy-based Poisson VQA and compare its performance, accuracy, and scaling behavior with BFGS and COBYLA under ideal and finite-shot sampling conditions.

This study aims to:
\begin{enumerate}
\item benchmark classical optimizers, including gradient-based (BFGS) and gradient-free
(COBYLA\cite{powell2007view}, sequential optimization\cite{nakanishi2020sequential}) approaches;
\item investigate the limitations of gradient-based methods, particularly in flat cost landscapes and
under finite-shot noise;
\item evaluate the performance of a previously proposed gradient-free sequential optimization method
when applied to VQAs to solve the Poisson equation;
\item assess the robustness and scalability of optimization methods under finite-shot sampling conditions, using both statevector and shot-based simulations.
\end{enumerate}
By systematically analyzing these aspects, this work seeks to contribute to the development of more reliable and scalable variational quantum solvers for PDE problems.

The remainder of this paper is organized as follows: algorithm formulation in Sect.~\ref{Sec:Formulation}, numerical verification in Sect.~\ref{Sec:verification}, and conclusions in Sect.~\ref{Sec:conclusion}.

\section{Algorithm Formulation}
\label{Sec:Formulation}
\subsection{Poisson Equation}
\label{Subsec:poisson}
A Poisson equation defined in an open bounded domain $\Omega=\{x;a<x<b\}$ with Dirichlet boundary conditions is defined as:
\begin{equation}
\begin{aligned}
- \nabla^2 u(x) &= f(x), \quad x \in \Omega, \\
u(x) &= 0, \quad x \in \partial \Omega.
\end{aligned}
\label{eq:poisson}
\end{equation}
where $x\in\mathbb{R}$ is the spatial coordinate, $\nabla^2$ is the Laplace operator,$f(x):\Omega\rightarrow\mathbb{C}$ is the source term of the Poisson equation. $\Omega$ is the domain of $u(x)$, and $\partial \Omega$ denotes the boundary of this domain. We use the variational method to solve for $u(x)$ in Eq.~\eqref{eq:poisson}. The variational formulation follows standard treatments in PDE theory and numerical analysis\cite{evans2022partial,quarteroni2006numerical}. The idea of transforming the Poisson equation problem into an optimization problem follows Refs.\cite{sato2021variational}. The cost function of $v(x)$ is defined as:
\begin{equation}
E[v]
=
\frac{1}{2}
\int_{\Omega}
\nabla v^* \cdot \nabla v \, dx
-
\frac{1}{2}
\int_{\Omega}
\left( f^* v + v^* f \right) \, dx .
\label{eq:cost_function}
\end{equation}
The solution $u(x)$ is the function $v(x)$ that minimizes this functional. We divide the domain $\Omega$ into $N+1$ equal parts and use the finite element method to discretize Eq.~\eqref{eq:cost_function}:
\begin{equation}
E[\boldsymbol{v}]
=
\frac{1}{2h} \, \boldsymbol{v}^\dagger A \boldsymbol{v}
-
\frac{h s}{2}
\left(
\boldsymbol{f}^\dagger \boldsymbol{v} + \boldsymbol{v}^\dagger \boldsymbol{f}
\right) .
\end{equation}
where $h=(b-a)/(N+1)$, $s=\sqrt{N/2}$, $\boldsymbol{v}$, and $\boldsymbol{f}$ are $N$-dimensional column vectors with $v_I = v(x_I)$ and $f_I = f(x_I)/s$ at the grid points $x_I=a+(I+1)h$, $I=0,1,2,\cdots,N-1$. $\boldsymbol{v}^\dagger$ and $\boldsymbol{f}^\dagger$ are their conjugate transposes, and $A$ is the positive definite matrix
\begin{equation}
A =
\begin{pmatrix}
2  & -1 &        &        &        \\
-1 & 2  & -1     &        &        \\
   & -1 & 2      & -1     &        \\
   &    & \ddots & \ddots & \ddots \\
   &    &        & -1     & 2
\end{pmatrix}
\end{equation}

\subsection{Variational Quantum Algorithm}
\label{Subsec:VQA}
If the grid point number $N$ is set to $N=2^n$, the variational method in Sect.~\ref{Subsec:poisson} can be implemented by $n$-qubit quantum computer. First, the classical vectors $\boldsymbol{v}$ and $\boldsymbol{f}$ are mapped into quantum kets:
\begin{align}
\ket{v}
=
\sum_{I=0}^{2^n-1} v_I \ket{I}
=
\sum_{i_0=0}^{1} \sum_{i_1=0}^{1} \cdots 
\nonumber\\
\cdots \sum_{i_{n-1}=0}^{1}
v_{i_{n-1}\cdots i_1 i_0}
\ket{i_{n-1}\cdots i_1 i_0},
\end{align}
\begin{align}
\ket{f}
=
\sum_{I=0}^{2^n-1} f_I \ket{I}
=
\sum_{i_0=0}^{1} \sum_{i_1=0}^{1} \cdots 
\nonumber\\
\cdots \sum_{i_{n-1}=0}^{1}
f_{i_{n-1}\cdots i_1 i_0}
\ket{i_{n-1}\cdots i_1 i_0}.
\end{align}
where $i_{n-1}\cdots i_1 i_0$ are the binary representation of $I$, $\ket{i_{n-1}\cdots i_1 i_0}$ is the $n$-qubit computational basis and defined as $\ket{i_{n-1}\cdots i_1 i_0}:=\ket{i_{n-1}}\bigotimes\cdots\bigotimes\ket{i_{1}}\bigotimes\ket{i_{0}}$ (tensor product of the two-level system $\{ \ket{i_q} = \ket{0} \ \text{or} \ \ket{1} \,;\; q = 0,1,\cdots,n-1 \}$)
The solution vector $\ket{v}$ can be implemented by the following trial quantum state with $\theta$ as quantum circuit parameter:
\begin{equation}
\ket{v}=r\ket{\psi(\theta)}=rU_{\psi}(\theta)\ket{0}
\label{eq:state_prepare}
\end{equation}
In this equation,$r$ is the norm of the vector, $U_{\psi}(\theta)$ is implemented by the quantum circuit Fig.~\ref{fig:circuits(a)} which is constructed using a hardware-efficient ansatz\cite{kandala2017hardware}, whose expressibility and entangling capability have been studied extensively\cite{sim2019expressibility}. In order to normalize the quantum state $\ket{v}$, it is necessary to separate the norm $r$ from $\ket{\psi(\theta)}$.
If we implement the source term by the quantum circuit $\ket{f}=U_f\ket{0}$, the cost function can be represented by the following:
\begin{align}
E&(r,\theta)
=
\frac{r^2}{2h} \, \bra{\psi(\theta)}A\ket{\psi(\theta)}
\nonumber\\
&-
\frac{h s}{2}r
\left(
\braket{f|\psi(\theta)} + \braket{\psi(\theta)|f}
\right) .
\end{align}
The following expression can be derived by completing the square:
\begin{align}
E&(r,\theta)
=
\frac{\braket{\psi|A|\psi}}{2h}
\left(
r
-
h^{2}s\,
\frac{\braket{f|\psi} + \braket{\psi|f}}
{2\braket{\psi|A|\psi}}
\right)^{2}
\nonumber\\
&-
\frac{h^{3}s^{2}}{2\braket{\psi|A|\psi}}
\left(
\frac{\braket{f|\psi} + \braket{\psi|f}}{2}
\right)^{2}
\end{align}
In the following expression, $L(\theta)$ denotes $E(r,\theta)$ minimized with respect to $r$ for fixed $\theta$:
\begin{align}
\label{eq:loss_function}
&L(\theta)
=
E\!\left(r_{\mathrm{opt}}(\theta), \theta\right)
\nonumber\\
&=
-\frac{h^{3}s^{2}}{2\braket{\psi|A|\psi}}
\left(
\frac{\braket{f|\psi} + \braket{\psi|f}}{2}
\right)^{2}
\nonumber\\
&\equiv
-\frac{h^{3}s^{2}}{2}
\frac{\braket{B}^{2}}{\braket{A}}
\end{align}
\begin{equation}
\label{eq:r_opt}
r_{\mathrm{opt}}(\theta)
=h^{2}s\,
\frac{\braket{f|\psi} + \braket{\psi|f}}
{2\braket{\psi|A|\psi}}
\end{equation}
The calculations of the expectations $\braket{A}\equiv\braket{\psi|A|\psi}$ and $\braket{B}\equiv\frac{\braket{f|\psi} + \braket{\psi|f}}{2}$ are shown in Sect.~\ref{subsec:implementation}.

\subsection{Optimization}
\label{Subsec:optimization}
The optimization methods for the cost function $L(\theta)$ can be broadly divided into methods that use gradients $\left(\partial L/\partial \theta_k,\,\partial^2 L/\partial \theta_k \partial \theta_l,\,\dots\right)$ and methods that do not use gradients. In this study, we investigate both. Parameterized quantum circuits $U_\psi(\theta)$ consist of Pauli rotation gates of the form $R_{\sigma}(\theta) = e^{-i\theta\sigma/2},
\;\sigma = X, Y, \text{or } Z$ [see Fig.~\ref{fig:circuits} for example], and gradients can be evaluated using the parameter-shift rule \cite{schuld2019evaluating, mitarai2018quantum}:
\begin{align}
\label{eq:1st_derivative1}
\frac{\partial L}{\partial \theta_k}
&=
-h^{3}s^{2}
\frac{\braket{B}}{\braket{A}}
\frac{\partial \braket{B}}{\partial \theta_k}
+
\frac{h^{3}s^{2}}{2}
\frac{\braket{B}^{2}}{\braket{A}^{2}}
\frac{\partial \braket{A}}{\partial \theta_k}
\\
\label{eq:1st_derivative2}
\frac{\partial \braket{B}}{\partial \theta_k}
&=
\frac{1}{2}\,
\braket{B\!\left(\boldsymbol{\theta} + \mathbf{e}_k \pi\right)}
\\
\label{eq:1st_derivative3}
\frac{\partial \braket{A}}{\partial \theta_k}
&=
\frac{1}{2}
\left\{
\braket{A\!\left(\boldsymbol{\theta} + \mathbf{e}_k \frac{\pi}{2}\right)}
-
\braket{A\!\left(\boldsymbol{\theta} - \mathbf{e}_k \frac{\pi}{2}\right)}
\right\}
\end{align}
where $\boldsymbol{\theta} + \mathbf{e}_k \alpha=(\theta_1, \theta_2, \dots, \theta_k + \alpha, \dots)$. In addition, we can derive $\partial L$ in the following way when we directly get $\braket{B}^2$ in the implementation of the quantum circuit.
\begin{align}
\label{eq:1st_derivative4}
\partial L
&=
-
\frac{h^{3}s^{2}}{2}
\left(
\frac{\partial \braket{B}^{2}}{\braket{A}}
-
\frac{\braket{B}^{2}}{\braket{A}^{2}}
\,\partial \braket{A}
\right)
\\
\label{eq:1st_derivative5}
\frac{\partial \braket{B}^{2}}{\partial \theta_k}
&=
\frac{1}{2}
\left\{
\braket{B\!\left(\boldsymbol{\theta} + \mathbf{e}_k \frac{\pi}{2}\right)}^{2}
-
\braket{B\!\left(\boldsymbol{\theta} - \mathbf{e}_k \frac{\pi}{2}\right)}^{2}
\right\}
\end{align}
In this way, the analytic first derivatives of the cost function can be obtained and thus we can avoid using numerically estimated gradients in the gradient-based method. An analytic gradient of this cost function was also derived in Ref.~\cite{sato2021variational}, where $\partial\braket{A}/\partial\theta_k$ is evaluated with an ancilla-assisted circuit; here it is evaluated with the parameter-shift rule instead. Note, however, that the analytic gradient is not cheaper to evaluate than a finite-difference gradient. For each of the $P$ circuit parameters, Eqs.~\eqref{eq:1st_derivative1}--\eqref{eq:1st_derivative3} require $\braket{A}$ at $\boldsymbol{\theta}\pm\mathbf{e}_k\pi/2$ and $\braket{B}$ at $\boldsymbol{\theta}+\mathbf{e}_k\pi$; together with $\braket{A}$ and $\braket{B}$ at $\boldsymbol{\theta}$, one gradient therefore requires $3+5P$ circuit executions, whereas one evaluation of $L$ requires three (two for $\braket{A}$ and one for $\braket{B}$, see Sect.~\ref{subsec:implementation}). The sequential optimization method investigated in this work follows Ref.~\cite{nakanishi2020sequential} and leverages the sinusoidal dependence of expectation values on circuit parameters. As shown in Fig.~\ref{fig:circuits(a)}, the $k$-th rotation gate can be written as follows:
\begin{equation}
R_{\sigma}(\theta_k)
=
e^{-i \frac{\theta_k}{2} \sigma}
=
I \cos \frac{\theta_k}{2}
-
i \sigma \sin \frac{\theta_k}{2}
\end{equation}
Both $\braket{A}$ and $\braket{B}^2$ in Eq.~\eqref{eq:loss_function} are quadratic forms of $\cos(\theta_k/2)$, $\sin(\theta_k/2)$, i.e., linear forms of $\cos(\theta_k)$, $\sin(\theta_k)$. Therefore, we have the following expression:
\begin{equation}
\label{eq:loss_sequential}
L(\theta)=\frac{a_k \cos \theta_k+b_k \sin \theta_k+c_k
}{d_k \cos \theta_k+e_k \sin \theta_k+1}
\end{equation}
where five parameters $a_k,b_k,c_k,d_k,e_k$ are constants independent of $\theta_k$. They can therefore be determined from five values $\theta_{k,j}=\theta_k+2\pi j/5$ $(j=0,1,2,3,4)$ by solving the following system of linear equations, where $L_{k,j}=L\!\left(\boldsymbol{\theta}+(\theta_{k,j}-\theta_k)\mathbf{e}_k\right)$:
\begin{equation}
\label{eq:linear_sys_sequential}
\begin{split}
&a_k\cos\theta_{k,j}+b_k\sin\theta_{k,j}+c_k\\
&\quad-L_{k,j}\left(d_k\cos\theta_{k,j}+e_k\sin\theta_{k,j}\right)=L_{k,j},
\end{split}
\end{equation}
for $j=0,1,2,3,4$. Once the parameters $a_k,b_k,c_k,d_k,e_k$ are determined, the cost function $L(\theta)$ can be minimized with respect to $\theta_k$ while the other parameters are fixed at their current values. The sequential optimization procedure is to repeatedly run the quantum circuits in order with respect to all $\theta_k$.

\section{Numerical verification}
\label{Sec:verification}
\subsection{Implementation of quantum algorithm with Hardware-efficient ansatz}
\label{subsec:implementation}
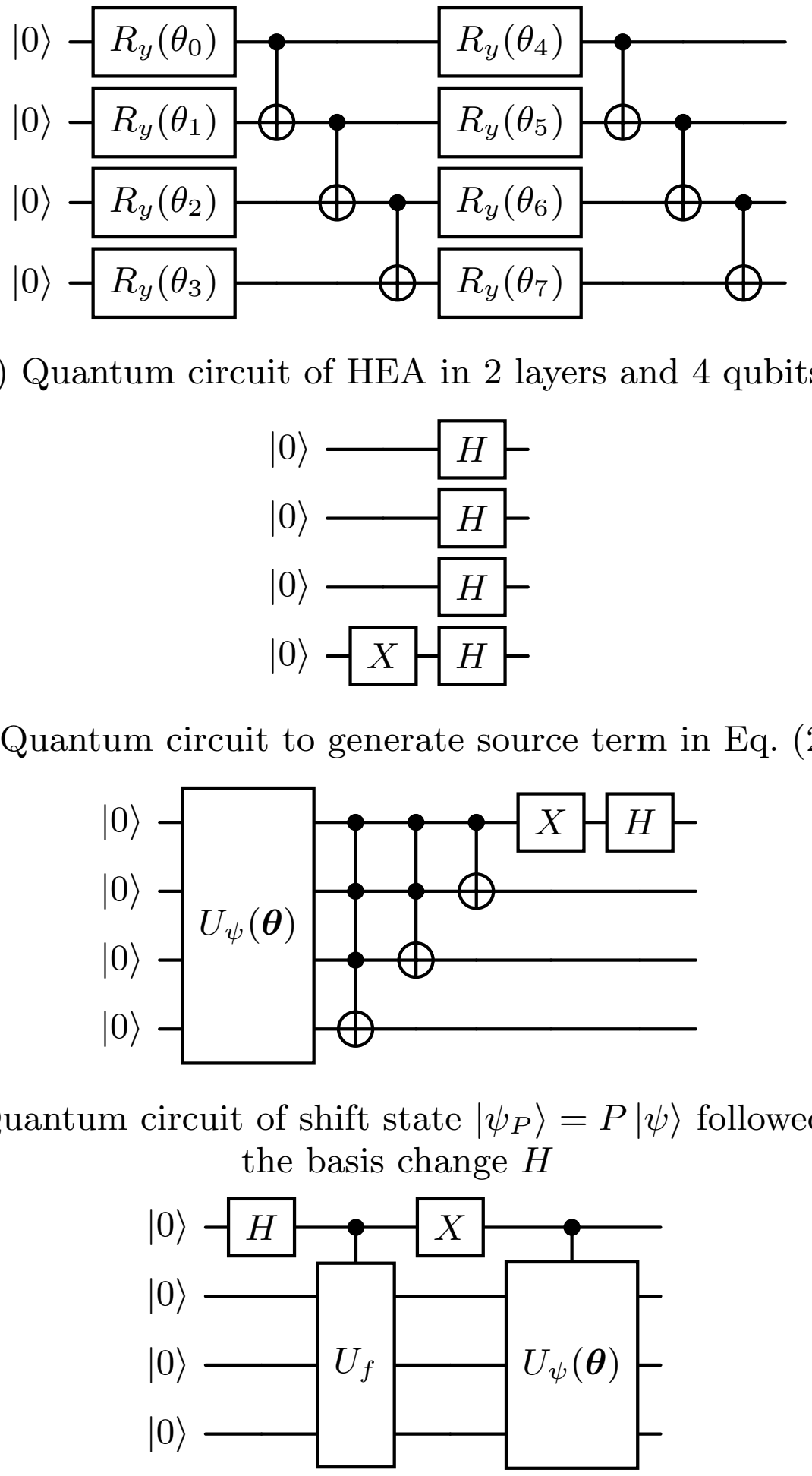
\begin{figure}
\begin{subfigure}{\columnwidth}
\begin{quantikz}[
    row sep={0.7cm,between origins},
    column sep=0.2cm
]
\lstick{$\ket{0}$}&\gate{R_y(\theta_0)}&\ctrl{1}&&&\gate{R_y(\theta_4)}&\ctrl{1}&&&
\\
\lstick{$\ket{0}$}&\gate{R_y(\theta_1)}&\targ{}&\ctrl{1}&&\gate{R_y(\theta_5)}&\targ{}&\ctrl{1}&&
\\
\lstick{$\ket{0}$}&\gate{R_y(\theta_2)}&&\targ{}&\ctrl{1}&\gate{R_y(\theta_6)}&&\targ{}&\ctrl{1}&
\\
\lstick{$\ket{0}$}&\gate{R_y(\theta_3)}&&&\targ{}&\gate{R_y(\theta_7)}&&&\targ{}&
\end{quantikz}
\caption{Quantum circuit of HEA in 2 layers and 4 qubits.}
\label{fig:circuits(a)}
\end{subfigure}
\begin{subfigure}{\columnwidth}
\begin{quantikz}[
    row sep={0.6cm,between origins},
    column sep=0.2cm
]
\lstick{$\ket{0}$}&&\gate{H}&
\\
\lstick{$\ket{0}$}&&\gate{H}&
\\
\lstick{$\ket{0}$}&&\gate{H}&
\\
\lstick{$\ket{0}$}&\gate{X}&\gate{H}&
\end{quantikz}
\caption{Quantum circuit to generate source term in  Eq.~\eqref{eq:source}}
\label{fig:circuits(b)}
\end{subfigure}
\begin{subfigure}{\columnwidth}
\begin{quantikz}[
    row sep={0.6cm,between origins},
    column sep=0.2cm
]
\lstick{$\ket{0}$}&\gate[4]{U_\psi(\boldsymbol{\theta})}&\ctrl{3}&\ctrl{2}&\ctrl{1}&\gate{X}&\gate{H}&
\\
\lstick{$\ket{0}$}&&\control{}&\control{}&\targ{}&&&
\\
\lstick{$\ket{0}$}&&\control{}&\targ{}&&&&
\\
\lstick{$\ket{0}$}&&\targ{}&&&&&
\end{quantikz}
\caption{Quantum circuit of shift state $\ket{\psi_P}=P\ket{\psi}$ followed by the basis change $H$}
\label{fig:circuits(c)}
\end{subfigure}
\begin{subfigure}{\columnwidth}
\begin{quantikz}[
    row sep={0.6cm,between origins},
    column sep=0.2cm
]
\lstick{$\ket{0}$}&\gate{H}&\ctrl{1}&\gate{X}&\ctrl{1}&
\\
\lstick{$\ket{0}$}&&\gate[3]{U_f}&&\gate[3]{U_\psi(\boldsymbol{\theta})}&
\\
\lstick{$\ket{0}$}&&&&&
\\
\lstick{$\ket{0}$}&&&&&
\\
\end{quantikz}
\caption{Quantum circuit for entanglement in Eq.~\eqref{eq:overlap}}
\label{fig:circuits(d)}
\end{subfigure}
\caption{Quantum circuit in 4 qubits for implementing the Variational Quantum Algorithm}
\label{fig:circuits}
\end{figure}

In this study, we adopted the hardware-efficient ansatz shown in Fig.~\ref{fig:circuits} as the trial quantum state $\ket{\psi(\theta)}$ of Eq.~\eqref{eq:state_prepare}. The domain is $(-1,1)$, and the source term is the step function $f(x)=-\operatorname{sgn}(x)/\sqrt{2}$. We use the energy-based Poisson formulation of Ref.~\cite{sato2021variational} and focus on comparing classical optimization strategies, including sequential gradient-free optimization, under ideal and finite-shot sampling conditions. 

The step function $f(x)$ mentioned above can be expressed by the following quantum circuit Fig.~\ref{fig:circuits}:
\begin{equation}
\ket{f}
=
U_f \ket{0}
=
H^{\otimes n}
\left(
X \otimes I^{\otimes (n-1)}
\right)
\ket{0}
\label{eq:source}
\end{equation}
Furthermore, the expected value $\braket{A}$ and $\braket{B}$ can be calculated as follows:
\begin{align}
\braket{A}
=
&2
-
\braket{\psi \mid I^{\otimes (n-1)} \otimes X \mid \psi}
\nonumber\\
&-
\braket{\psi_P \mid I^{\otimes (n-1)} \otimes X \mid \psi_P}
\nonumber\\
&+
\braket{\psi_P \mid I_0^{\otimes (n-1)} \otimes X \mid \psi_P}
\label{eq:A}
\\
\braket{B}
=
&\braket{\psi,f \mid I^{\otimes n} \otimes X \mid \psi,f}
\label{eq:B}
\end{align}

Here, $\ket{\psi_P}=P\ket{\psi}$, $P=\sum_{I=0}^{2^n-1}\ket{(I+1)\bmod 2^n}\bra{I}$ is the shift operator in Fig.~\ref{fig:circuits(c)}, $I=\ket{0}\bra{0}+\ket{1}\bra{1}$, $
X=\ket{0}\bra{1}+\ket{1}\bra{0}$, $I_0=\ket{0}\bra{0}$ are respectively the identity operator, Pauli $X$ operator, and projector onto $\ket{0}$. In addition, the state $\ket{\psi, f}$ is defined by the following equation using an auxiliary bit in Fig.~\ref{fig:circuits(d)}:
\begin{equation}
\ket{\psi,f}
=
\frac{1}{\sqrt{2}}
\left(
\ket{f} \otimes \ket{0}
+
\ket{\psi(\theta)} \otimes \ket{1}
\right)
\label{eq:overlap}
\end{equation}
The calculation of the expectation value for each term in Eq.~\eqref{eq:A} and Eq.~\eqref{eq:B} is reduced to a bit measurement by converting it into the computational basis.
\begin{align}
&\braket{\psi \mid I^{\otimes (n-1)} \otimes X \mid \psi}
=
\braket{\bar{\psi} \mid I^{\otimes (n-1)} \otimes Z \mid \bar{\psi}}
\nonumber\\
&=\sum_{i_0=0}^{1} \sum_{i_1=0}^{1} \cdots \sum_{i_{n-1}=0}^{1}
(-1)^{i_0}
\left|
\braket{i_{n-1}\cdots i_0 \mid \bar{\psi}}
\right|^2
\\
&\braket{\psi_P \mid I^{\otimes (n-1)} \otimes X \mid \psi_P}
=
\braket{\bar{\psi}_P \mid I^{\otimes (n-1)} \otimes Z \mid \bar{\psi}_P}
\nonumber\\
&=\sum_{i_0=0}^{1} \sum_{i_1=0}^{1} \cdots \sum_{i_{n-1}=0}^{1}
(-1)^{i_0}
\left|
\braket{i_{n-1}\cdots i_0 \mid \bar{\psi}_P}
\right|^2
\\
&\braket{\psi_P \mid I_0^{\otimes (n-1)} \otimes X \mid \psi_P}
=
\braket{\bar{\psi}_P \mid I_0^{\otimes (n-1)} \otimes Z \mid \bar{\psi}_P}
\nonumber\\
&=\sum_{i_0=0}^{1}
(-1)^{i_0}
\left|
\braket{0\cdots 0\, i_0 \mid \bar{\psi}_P}
\right|^2
\\
&\braket{\psi,f \mid I^{\otimes n} \otimes X \mid \psi,f}
=
\braket{\bar{\psi},\bar{f} \mid I^{\otimes n} \otimes Z \mid \bar{\psi},\bar{f}}
\nonumber\\
&=\sum_{i_0=0}^{1} \sum_{i_1=0}^{1} \cdots \sum_{i_n=0}^{1}
(-1)^{i_0}
\left|
\braket{i_n\cdots i_0 \mid \bar{\psi},\bar{f}}
\right|^2
\end{align}
Here, $\ket{\bar{\psi}}
=
I^{\otimes (n-1)} \otimes H \ket{\psi}$, $\ket{\bar{\psi}_P}
=
I^{\otimes (n-1)} \otimes H \ket{\psi_P}$, $\ket{\overline{\psi}, \overline{f}}
=
I^{\otimes n} \otimes H \ket{\psi,f}$. The algorithm above is implemented by the quantum simulator Qulacs\cite{Qulacs} and is discussed in the following.

\subsection{Numerical verification using statevector simulator}
\label{subsec:sim_sv}
First, to evaluate the performance of the hardware-efficient ansatz adopted in this research, numerical verification is performed using a ``statevector simulator'' that simulates the operation of a quantum computer as a matrix on a classical computer. This is equivalent to measuring the expectation value of observables with an infinite number of samplings by a perfect quantum computer with no sampling noise. For this implementation, a circuit of 2 layers of hardware-efficient ansatz is implemented by 4 qubits ($N=2^4=16$ grid points, $P=8$ circuit parameters $\theta$, see Fig.~\ref{fig:circuits(a)}) to serve as $\ket{\psi(\theta)}$ in Eq.~\eqref{eq:state_prepare}. The initial values of the circuit parameters $\theta_{\mathrm{init}}$ are set to zero. BFGS is used as the gradient-based optimizer, either with gradients estimated by finite differences (denoted BFGS) or with the analytic gradient of Eqs.~\eqref{eq:1st_derivative1}--\eqref{eq:1st_derivative3} [denoted BFGS(jac)], while COBYLA and the sequential method are used as gradient-free optimizers. BFGS and COBYLA are taken from SciPy~\cite{virtanen2020scipy} with a tolerance of $10^{-8}$ and at most 5000 iterations, and the sequential method performs 10 sweeps over all parameters. Throughout this paper, the measurement count denotes the number of cost-function evaluations. One evaluation of $L$ corresponds to three circuit executions, so one analytic gradient is counted as $(3+5P)/3$ evaluations, and each parameter update of the sequential method costs five evaluations [Eq.~\eqref{eq:linear_sys_sequential}].

\begin{figure*}
\centering
\includegraphics[width=0.8\textwidth]{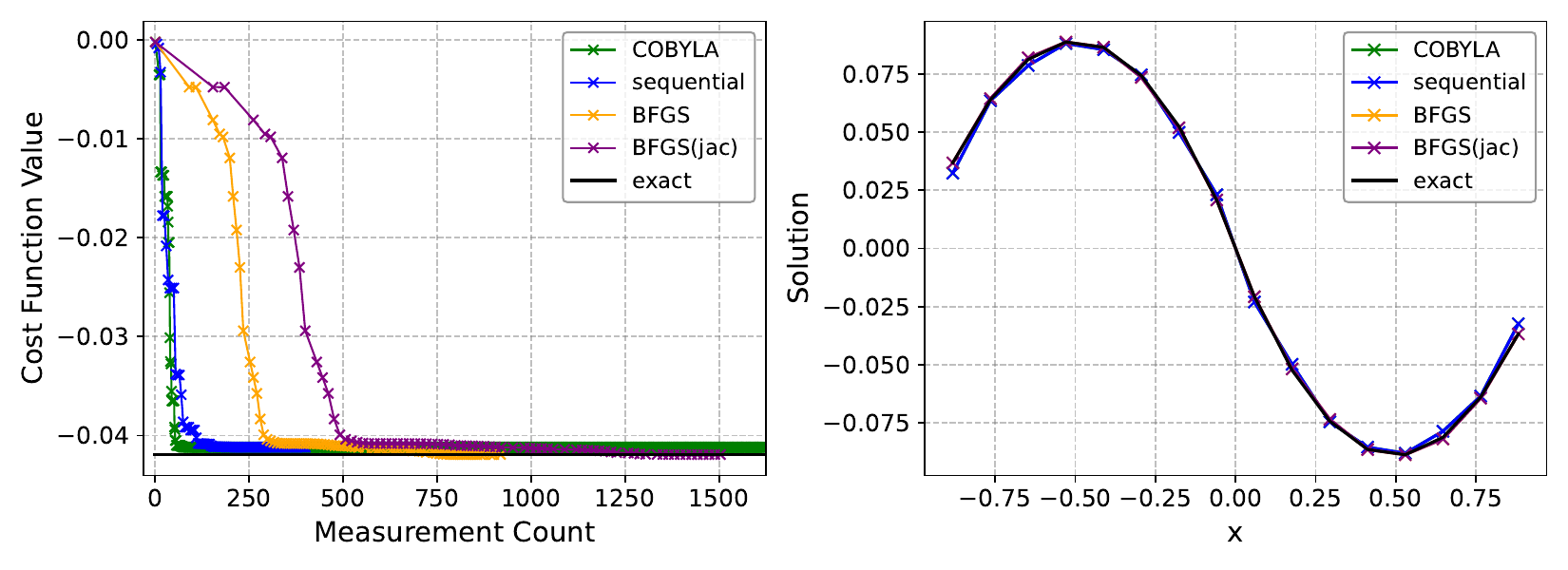}
\caption{Statevector simulation with a 2-layer HEA on 4 qubits ($\theta_{\mathrm{init}}=0$). Left: cost function value versus measurement count (number of cost-function evaluations) for sequential optimization, COBYLA, and BFGS with finite-difference (BFGS) and analytic [BFGS(jac)] gradients; COBYLA stays at the same value until its iteration limit. Right: the corresponding solutions. The black lines show the exact minimum of the cost function and the exact solution.}
\label{fig:loss_sv}
\end{figure*}

As shown in Fig.~\ref{fig:loss_sv}, all optimizers reproduce the exact solution well when there is no sampling noise, confirming that the hardware-efficient ansatz works effectively. We quantify the accuracy mainly by the fidelity $F=|\langle\mathbf{u}_{\mathrm{exact}}|\psi(\bm{\theta}_{\mathrm{opt}})\rangle|$, where $\ket{\mathbf{u}_{\mathrm{exact}}}$ is the exact normalized solution of the Poisson equation and $\ket{\psi(\bm{\theta}_{\mathrm{opt}})}$ is the optimized state; $F$ measures the shape of the solution independently of the norm $r$ in Eq.~\eqref{eq:state_prepare}. BFGS with both finite-difference and analytic gradients reaches $L=-0.041935$, close to the exact minimum $-0.041954$, with $F=0.99998$. COBYLA and the sequential method both converge to $L=-0.041195$ with $F=0.9996$ (the relative error $\varepsilon=\|\mathbf{u}-\mathbf{u}_{\mathrm{exact}}\|/\|\mathbf{u}_{\mathrm{exact}}\|$ of the solution vector is $3.35\times10^{-2}$, compared with $6.81\times10^{-3}$ for BFGS). This point is a stationary point of the cost function at which the Hessian has one nearly vanishing negative eigenvalue ($\approx-1\times10^{-7}$) along the combination $\theta_0+\theta_4$ of the two rotation angles on the first qubit, i.e., an extremely flat saddle point that neither gradient-free method escapes; the sequential method remains there even after 200 sweeps. On the other hand, COBYLA and the sequential method reach $L<-0.040$ within about 50 and 110 evaluations, respectively, whereas BFGS requires about 300 evaluations with finite-difference gradients and about 510 with analytic gradients. Evaluating the gradient analytically does not reduce the number of evaluations in this setting (about $1.5\times10^3$ in total, compared with $9.2\times10^2$ with finite-difference gradients), because each analytic gradient requires $3+5P$ circuit executions (Sect.~\ref{Subsec:optimization}), i.e., about 14 cost evaluations for $P=8$, whereas a forward-difference gradient requires only about $P$. In the following section, the robustness of the optimizers is analyzed in the presence of sampling noise.

\subsection{Numerical verification using a sampling simulator}
\label{subsec:sim_sample}
\begin{figure*}
\centering
\includegraphics[width=0.8\textwidth]{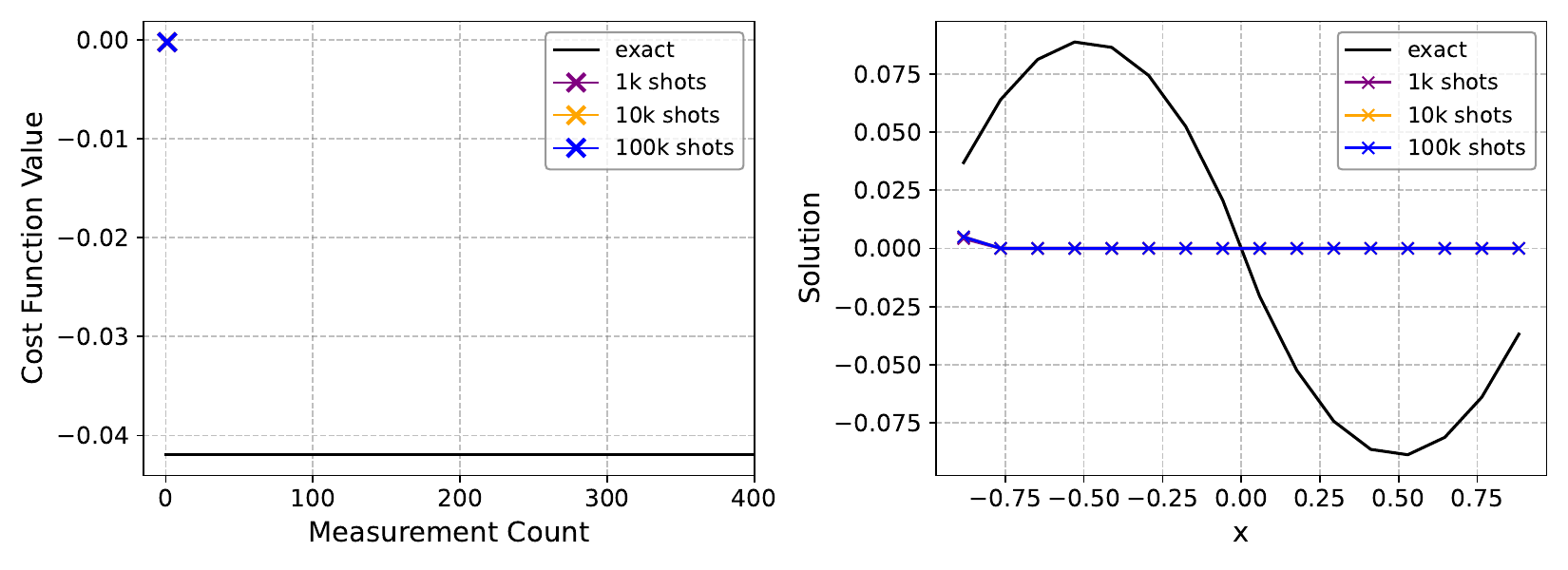}
\caption{Results of BFGS optimization with analytic derivatives applied to the cost $L$ under different numbers of measurement shots. For each number of shots, the run with the median fidelity among 20 runs is shown; in these runs the optimization terminates at the initial point, so that the results for the three numbers of shots overlap.}
\label{fig:bfgs_jac_sample}
\end{figure*}

\begin{figure*}
\centering
\includegraphics[width=0.8\textwidth]{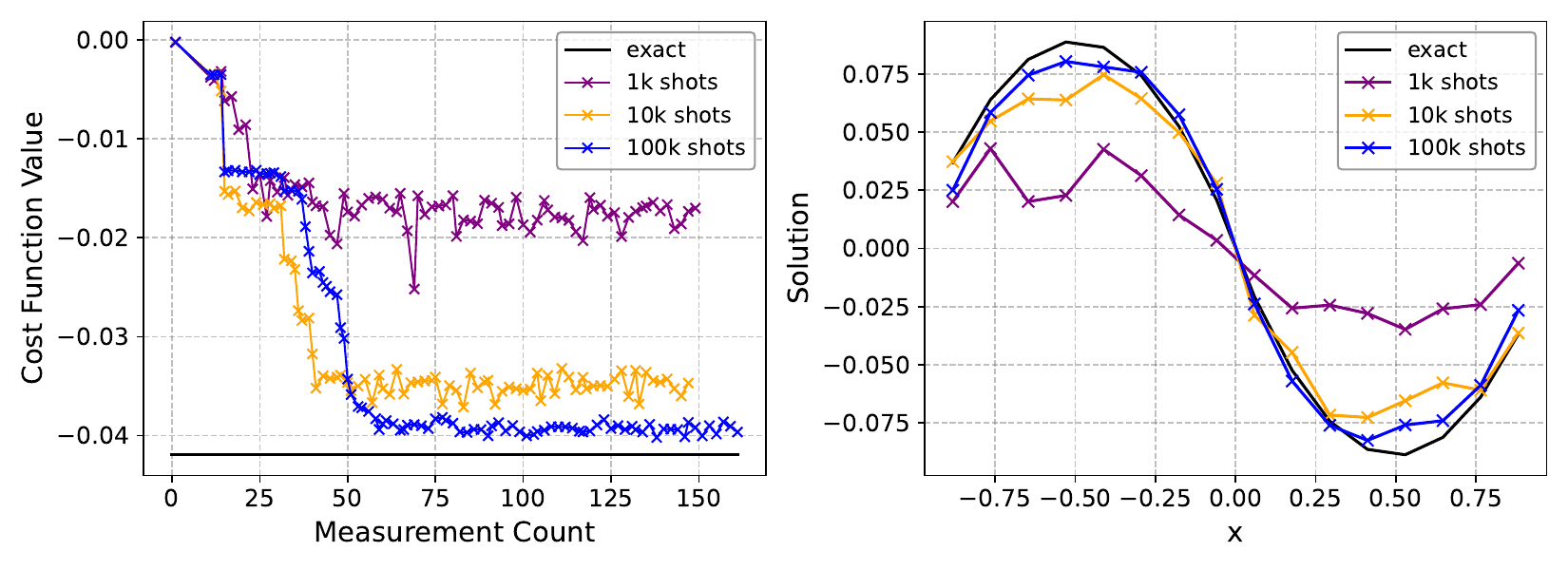}
\caption{Results of COBYLA optimization under different numbers of measurement shots. For each number of shots, the run with the median fidelity among 20 runs is shown.}
\label{fig:COBYLA_sample}
\end{figure*}

\begin{figure*}
\centering
\includegraphics[width=0.8\textwidth]{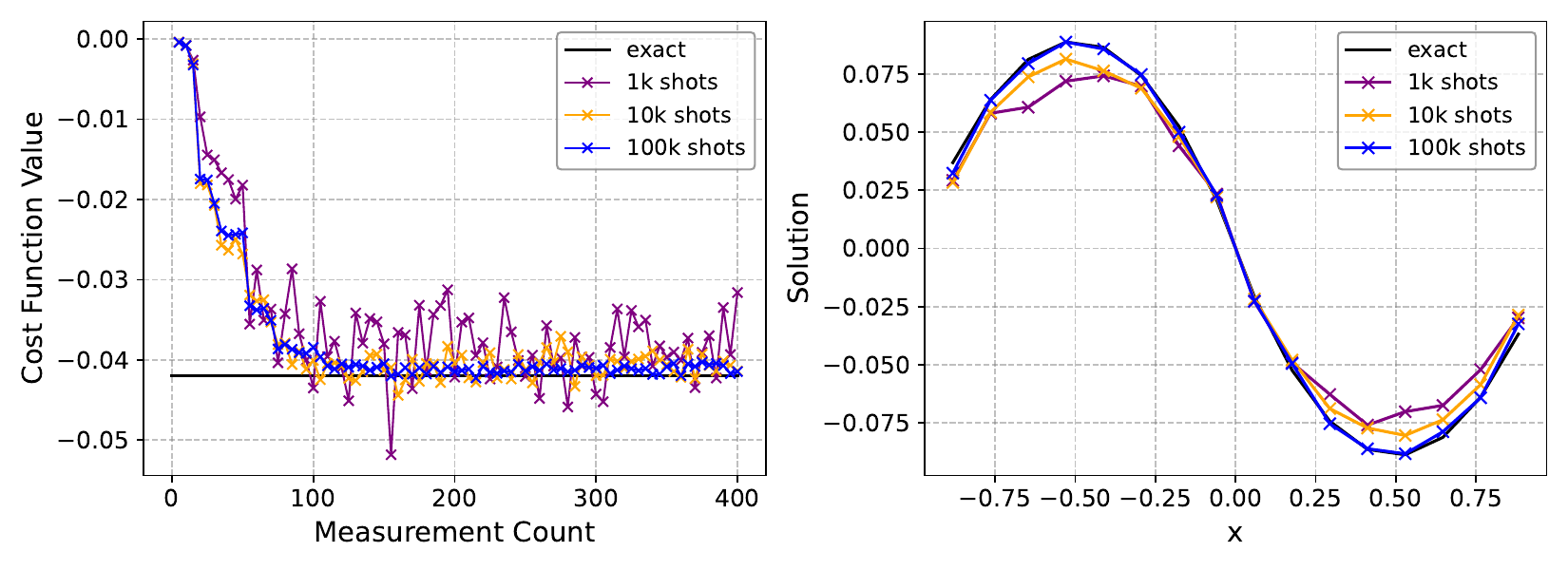}
\caption{Results of sequential optimization under different numbers of measurement shots. For each number of shots, the run with the median fidelity among 20 runs is shown.}
\label{fig:seq_sample}
\end{figure*}

To analyze the influence of finite-shot sampling, we first calculate the exact probability distribution of the measured bit strings and then use a sampling simulator to draw a finite number of outcomes. Thus, the cost function in Eq.~\eqref{eq:loss_function}, the derivatives in Eqs.~\eqref{eq:1st_derivative1}--\eqref{eq:1st_derivative3}, and the cost values used in the sequential optimization in Eqs.~\eqref{eq:loss_sequential} and \eqref{eq:linear_sys_sequential} are estimated from finite-sample means. Sampling noise arises from the finite number of measurement shots and follows standard statistical scaling\cite{mitarai2018quantum,cerezo2021cost}. No decoherence, gate errors, or readout errors are included. The simulation conditions other than the number of shots are the same as in Sect.~\ref{subsec:sim_sv}. Because the optimization under sampling noise is stochastic, each optimizer is run 20 times for each number of shots (1k, 10k, 100k, and 1M), starting from $\theta_{\mathrm{init}}=0$; the runs differ only in the realization of the sampling noise. Figures~\ref{fig:bfgs_jac_sample}--\ref{fig:seq_sample} show, for 1k, 10k, and 100k shots, the run whose fidelity is the median of the 20 runs, and Table~\ref{tab:sampling} summarizes all runs; a run is regarded as successful if $F\geq0.99$. We use the fidelity rather than the relative error $\varepsilon$ as the main measure because $\varepsilon$ also contains the error of the norm $r$ in Eq.~\eqref{eq:r_opt}, which is estimated from $\braket{A}$ and $\braket{B}$ and fluctuates strongly with a small number of shots. Under sampling, the cost values plotted in Figs.~\ref{fig:bfgs_jac_sample}--\ref{fig:seq_sample} are finite-shot estimates of $L$ at the current parameters, and the reported solution corresponds to the parameters with the lowest estimated cost along the optimization trajectory. Individual estimates can lie below the exact minimum because the estimate of $\braket{B}^2/\braket{A}$ fluctuates; the variational bound holds only for the exact cost.

\begin{table*}
\caption{\label{tab:sampling}Median fidelity $F=|\langle\mathbf{u}_{\mathrm{exact}}|\psi(\bm{\theta}_{\mathrm{opt}})\rangle|$ and, in parentheses, the number of runs with $F\geq0.99$ out of 20 independent runs under finite-shot sampling (4 qubits, 2-layer HEA, $\theta_{\mathrm{init}}=0$). BFGS(jac) is applied to the cost $L$ of Eq.~\eqref{eq:loss_function} and, in the second row, to the normalized cost $\tilde{L}=L/(h^3s^2/2)$.}
\begin{ruledtabular}
\begin{tabular}{lcccc}
Optimizer & 1k shots & 10k shots & 100k shots & 1M shots \\
\hline
BFGS(jac) & 0.1372 (0/20) & 0.1372 (0/20) & 0.1372 (1/20) & 0.1372 (6/20) \\
BFGS(jac), normalized $\tilde{L}$ & 0.7738 (0/20) & 0.9935 (12/20) & 0.9976 (14/20) & 0.9993 (20/20) \\
COBYLA & 0.9522 (0/20) & 0.9914 (12/20) & 0.9955 (19/20) & 0.9976 (20/20) \\
Sequential & 0.9973 (20/20) & 0.9993 (20/20) & 0.9996 (20/20) & 0.9996 (20/20) \\
\end{tabular}
\end{ruledtabular}
\end{table*}


Figure~\ref{fig:bfgs_jac_sample} shows the results of BFGS with analytic derivatives under sampling noise. In almost all runs, the optimization terminates near the initial point after at most a few iterations, so that the median fidelity remains at its initial value of 0.137 for all numbers of shots; only 1 and 6 of the 20 runs reach $F\geq0.99$ with 100k and 1M shots, respectively (Table~\ref{tab:sampling}), and these runs require about $8\times10^2$ cost evaluations. This is not caused by an inaccurate gradient. At $\theta_{\mathrm{init}}=0$, the exact gradient has the norm $|\nabla L|=5.8\times10^{-4}$, whereas the shot-noise standard deviation of its estimate is $8.7\times10^{-5}$, $2.9\times10^{-5}$, and $9.0\times10^{-6}$ for 1k, 10k, and 100k shots; the gradient is thus estimated with a signal-to-noise ratio between 7 and 64. Instead, the line search fails~\cite{nocedal2006numerical}. With the initial inverse-Hessian approximation set to the identity, the first trial step has the length $|\nabla L|$, so the expected decrease of the cost is of the order of $|\nabla L|^2\approx3\times10^{-7}$. This is more than an order of magnitude smaller than the shot-noise standard deviation of the estimated cost itself ($5.1\times10^{-5}$, $1.7\times10^{-5}$, and $5.1\times10^{-6}$ for 1k, 10k, and 100k shots), so that the decrease cannot be resolved by the line search.

The line search can be made to work by rescaling the cost. Multiplying the cost by a constant $c$ leaves its minimizer unchanged but multiplies the gradient by $c$ and the expected decrease in the first step by $c^2$, whereas the noise grows only by $c$. For the normalized cost $\tilde{L}=L/(h^3s^2/2)$, i.e., $c=2/(h^3s^2)\approx1.5\times10^2$, the ratio of the expected decrease to the noise rises to about 1, 3, and 10 for 1k, 10k, and 100k shots. Accordingly, BFGS applied to $\tilde{L}$ reaches $F\geq0.99$ in 0, 12, 14, and 20 of the 20 runs for 1k, 10k, 100k, and 1M shots, respectively (Table~\ref{tab:sampling}), using a median of about $7\times10^2$ cost evaluations in the successful runs. When it succeeds, it can reach a higher fidelity than the sequential method because it is not stopped at the saddle point discussed in Sect.~\ref{subsec:sim_sv} (best $F=0.99991$ with 100k shots and $0.99996$ with 1M shots); with 1k shots, however, it still fails in all runs. COBYLA and the sequential method, which minimizes the reconstructed one-parameter profile exactly, require no line search and are invariant to such a rescaling.

Figure~\ref{fig:COBYLA_sample} shows that although the gradient-free COBYLA method, which uses neither gradients nor a line search, proceeds smoothly, its convergence is degraded by finite-shot fluctuations in the relatively flat sampled loss landscape. The degradation is more severe for smaller numbers of shots: the median fidelity is 0.952, 0.991, 0.996, and 0.998, and 0, 12, 19, and 20 of the 20 runs reach $F\geq0.99$ for 1k, 10k, 100k, and 1M shots, respectively.

Compared with BFGS and COBYLA, the gradient-free sequential optimizer (Fig.~\ref{fig:seq_sample}) gives the best results under sampling. All 20 runs reach $F\geq0.99$ for every number of shots, including 1k shots, with median fidelities of 0.9973, 0.9993, 0.9996, and 0.9996 for 1k, 10k, 100k, and 1M shots, respectively. The relative error $\varepsilon$, which additionally contains the error of the estimated norm $r$, has a median of 0.116 with 1k shots and decreases to $3.3\times10^{-2}$ with 100k and 1M shots, where the runs approach the same stationary point as in the statevector simulation. Each run uses 400 cost evaluations, fewer than the successful BFGS runs with the normalized cost (median about $7\times10^2$). The sequential optimizer is therefore the most robust of the three against sampling noise.

\subsection{Scalability compared with BFGS}
In the previous sections, we analyzed the advantages of the gradient-free sequential optimization over COBYLA and gradient-based BFGS optimizations in robustness, with all simulations performed using a 2-layer hardware-efficient ansatz on 4 qubits. For a 4-qubit system, the discretized one-dimensional problem has dimension $N = 2^4 = 16$. 
In this section, we investigate the scaling behavior of the sequential optimization method as the circuit complexity increases. The number of qubits is varied to examine the trade-off between the scale of the problem and optimization performance. For the experiments in this section, we consider $n = 4,\dots,8$ qubits, i.e., the same one-dimensional Poisson problem as in the previous sections discretized on $N=2^n$ grid points. To reflect the effect of randomness on optimization processes, the initial values of the circuit parameters $\theta_{\mathrm{init}}$ in Eq.~\eqref{eq:state_prepare} are drawn independently from the uniform distribution on $[0,1)$. The fidelity $F$ defined in Sect.~\ref{subsec:sim_sv} is evaluated for the result $\ket{\psi(\bm{\theta}_{\mathrm{opt}})}$ of the sequential optimization. For each combination of the numbers of qubits and layers, the optimization is run 100 times with 1000 shots per measurement, each run performing 100 sweeps over all parameters, and the median fidelity over the 100 runs is reported. For comparison, BFGS(jac) is run under the same conditions (random $\theta_{\mathrm{init}}$ and the same sampling simulator) for $n=4$, 5, and 6 qubits and 2, 5, 6, 7, and 8 layers, applied to both $L$ and $\tilde{L}$, with 1k, 10k, and 100k shots, 8 runs per configuration, and at most 2000 iterations.

\begin{table*}
\caption{\label{tab:scaling}Median fidelity $F$ and, in parentheses, the number of runs with $F\geq0.99$ out of 8 for BFGS(jac) applied to the normalized cost $\tilde{L}$ with random initial parameters $\theta_{\mathrm{init}}\in[0,1)$. For the same configurations, the sequential optimizer reaches median fidelities of at least 0.98 with 1k shots (Fig.~\ref{fig:scalability}). Applied to $L$, BFGS reaches $F\geq0.99$ in none of the runs for any number of shots.}
\begin{ruledtabular}
\begin{tabular}{llccccc}
Qubits & Shots & 2 layers & 5 layers & 6 layers & 7 layers & 8 layers \\
\hline
4 & 1k & 0.410 (0) & 0.631 (0) & 0.689 (0) & 0.560 (0) & 0.743 (0) \\
4 & 100k & 0.999 (5) & 0.999 (7) & 0.995 (6) & 0.994 (5) & 0.980 (4) \\
5 & 1k & 0.062 (0) & 0.141 (0) & 0.544 (0) & 0.764 (0) & 0.788 (0) \\
5 & 100k & 0.493 (0) & 0.995 (5) & 0.991 (4) & 0.975 (2) & 0.982 (3) \\
6 & 1k & 0.058 (0) & 0.028 (0) & 0.496 (0) & 0.099 (0) & 0.771 (0) \\
6 & 100k & 0.981 (0) & 0.246 (0) & 0.940 (1) & 0.950 (0) & 0.927 (0) \\
\end{tabular}
\end{ruledtabular}
\end{table*}

\begin{figure}
\centering
\includegraphics[width=\columnwidth]{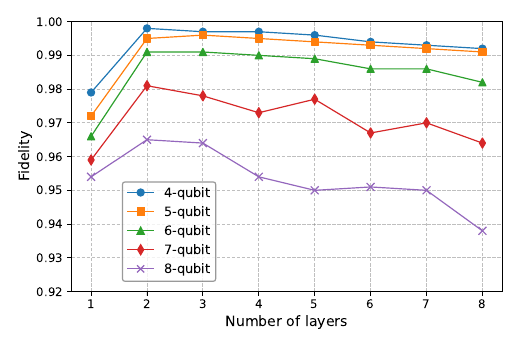}
\caption{Median fidelity $|\langle\mathbf{u}_{\mathrm{exact}}|\psi(\bm{\theta}_{\mathrm{opt}})\rangle|$ over 100 runs of sequential optimization (1000 shots, 100 sweeps per run) versus the number of ansatz layers for 4--8 qubits.}
\label{fig:scalability}
\end{figure}
Figure~\ref{fig:scalability} shows the dependence of the median fidelity on the number of ansatz layers for different system sizes. For all numbers of qubits, at least two ansatz layers are needed to reach high fidelity. With two or more layers, the median fidelity is at least 0.98 for up to 6 qubits and decreases only gradually with the number of qubits, to about 0.94 for 8 qubits and 8 layers.

BFGS, in contrast, deteriorates rapidly with the system size (Table~\ref{tab:scaling}). Applied to $L$, it reaches $F\geq0.99$ in none of the 360 runs for 4--6 qubits, even with 100k shots. Applied to $\tilde{L}$, it fails in all 120 runs with 1k shots, the number of shots used for the sequential optimizer, with median fidelities between 0.03 and 0.79. Even with 100 times more shots, it reaches $F\geq0.99$ in 27 of the 40 runs for 4 qubits, in 14 for 5 qubits, and in only 1 for 6 qubits, where the median fidelity ranges from 0.25 to 0.98. The sequential optimizer thus scales considerably better than BFGS: with 1k shots, it maintains median fidelities of at least 0.98 up to 6 qubits, where BFGS fails even with 100k shots.

Deeper circuits provide a richer parameter space but can also be harder to train; increasingly flat optimization landscapes and vanishing gradients are known difficulties for sufficiently expressive variational circuits\cite{sim2019expressibility,mcclean2018barren,holmes2022connecting}. For the Poisson cost, the gradient magnitude also decreases with the number of qubits~\cite{sato2021variational}, which makes the line search of BFGS increasingly sensitive to shot noise (Sect.~\ref{subsec:sim_sample}). The sequential method, which requires neither gradients nor a line search, remains effective for the system sizes and circuit depths considered here.

\section{Conclusion}
\label{Sec:conclusion}
In summary, we investigated a variational quantum algorithm for solving the one-dimensional Poisson equation, focusing on the role of classical optimization. By comparing gradient-based BFGS with gradient-free COBYLA and sequential optimization under ideal and finite-shot sampling conditions, we found that, without sampling noise, all optimizers reproduce the exact solution with fidelities above 0.999, and the gradient-free methods approach the minimum with several times fewer cost-function evaluations than BFGS. Under finite-shot sampling, BFGS terminates near the initial point in almost all runs: the expected decrease of the cost in its line search is much smaller than the shot noise of the cost, so that the line search fails even though the gradient itself is estimated accurately. Rescaling the cost raises the expected decrease relative to the noise, so that BFGS then succeeds in most runs with 10k or more shots and can reach a higher fidelity than the sequential method, but it still fails in all runs with 1k shots and requires more cost evaluations. COBYLA also shows degraded convergence in a flat sampled loss landscape, particularly with few shots. In contrast, sequential gradient-free optimization is substantially more robust in the tests considered here: all runs reach a fidelity of at least 0.99 for every number of shots from 1k to 1M, using fewer cost evaluations than the successful BFGS runs. In the scalability tests with 1000 shots, the sequential optimizer maintains median fidelities of at least 0.98 for up to 6 qubits, decreasing only gradually to about 0.94 for 8 qubits, whereas BFGS fails in all runs for 4--6 qubits with or without rescaling and still fails in all but one of the 6-qubit runs with 100 times more shots. These results indicate that parameter-wise sequential optimization is a useful strategy for improving the finite-shot trainability of the energy-based Poisson VQA.

\section*{Acknowledgments}
This research was supported in part by Grants-in-Aid for Scientific Research
(Grant Nos. JP21K18903, JP22H05025, and JP25K01688) from the Ministry
of Education, Culture, Sports, Science and Technology (MEXT) of Japan.
This research was also partially supported by MEXT Quantum Leap
Flagship Program (MEXT Q-LEAP) Grant Number JPMXS0118067246
and JST COI-NEXT Grant Number JPMJPF2221. This work was also partly supported by IBM-UTokyo lab, RIKEN TRIP initiative, and Toshiba Corporation.
OpenAI ChatGPT (GPT-5.6 Sol) and Anthropic Claude (Claude Opus 5.5) were used during manuscript preparation
to assist with language editing, literature-context checks, and technical consistency checks. All AI-assisted suggestions were critically reviewed and independently
verified by the authors, who take full responsibility for the content of the manuscript.

\section*{Declarations}
\setlength{\parskip}{0pt}

\noindent\textit{Funding.} The funding sources of this work are listed in the Acknowledgments.

\textit{Competing interests.} K.H. is an employee of Toshiba Corporation, which partly funded this work. The other authors declare no competing interests.

\textit{Ethics approval and consent.} Not applicable.

\textit{Data and code availability.} The data and source code supporting the findings of this article are
not publicly available at the time of publication because the source
code is under active development. They are available from the
corresponding author upon reasonable request.

\bibliography{references}%

\end{document}